\documentclass[9pt,twocolumn,twoside]{opticajnl}
\journal{opticajournal} 

\setboolean{shortarticle}{true}
\usepackage{lineno}
\usepackage{comment}
\usepackage{amsmath}
\usepackage{graphicx}
\usepackage{color}
\usepackage{booktabs}
\usepackage{siunitx}

\title{Quantum Noise Locking an All-fiber Squeezer with a Laser Actuator}

\author[1*]{Hilma Karlsson}
\author[2]{Chathura P. Bandutunga}
\author[1]{Erik A. T. Svanberg}
\author[1]{Daniel Voigt}
\author[1]{Vaishali Adya}

\affil[1]{Department of Applied Physics, KTH Royal Institute of Technology, Roslagstullsbacken 21, Stockholm SE-106 91, Sweden}
\affil[2]{Centre for Gravitational Astrophysics, College of Science, Australian National University, Acton, Australian Capital Territory 2601, Australia}

\affil[*]{hilmak@kth.se}

\begin{abstract}
We demonstrate quantum noise locking of a squeezed light source in which the laser frequency serves as the phase actuator. An effective delay between the squeezed and local oscillator paths of an all-fiber, single pass, type-0 PPLN waveguide squeezer at 1545 nm converts laser frequency tuning into homodyne angle control, eliminating the need for fiber stretchers, in-line phase modulators and auxiliary control fields. A loop with 40 Hz bandwidth locks to either quadrature, allowing for a direct measurement of 4.1 dB of squeezing and 12.1 dB of anti-squeezing from 1 MHz up to 1 GHz. Pump power scans for this measurement yield a total efficiency of 66\%  and 38.9 mrad of residual phase noise.
\end{abstract}

\setboolean{displaycopyright}{false} 

\begin{document}

\maketitle

\section{Introduction}
Squeezed states of light are a central non-classical resource in continuous variable quantum optics. By redistributing quantum uncertainty between two conjugate field quadratures, squeezing enables phase sensitive measurements with a noise variance below the shot-noise level of a coherent state \cite{ caves1981,andersen2016,Schnabel2017}. This technology is now routinely employed in gravitational wave observatories\cite{tse2019,acernese2019, de_marco_einsteinpodolskyrosen_2025}, has enabled stimulated Raman microscopy beyond the photodamage limited sensitivity attainable with classical illumination\cite{casacio2021}, and provides a resource for continuous variable quantum communication \cite{gehring2015,nguyen2025} and computing \cite{yokoyama_full-stack_2026}. These applications motivate the need for squeezed light sources that combine high noise reduction with long term stability, broad bandwidth, and ease of deployability.

Resonant bulk crystal based optical parametric oscillators have demonstrated 15~dB of directly measured squeezing \cite{vahlbruch_detection_2016} and remain an important benchmark for low-loss squeezed light generation. Their use, however, requires stabilization of the optical cavity and careful maintenance of spatial mode matching. Guided wave sources based on periodically poled lithium niobate (PPLN) offer a complementary route towards compact and alignment insensitive operation. In a single pass waveguide optical parametric amplifier (OPA), the resonator and its associated cavity length control are eliminated. The squeezing bandwidth is then governed primarily by the phase matching bandwidth of the nonlinear interaction and can extend to the terahertz regime \cite{kashiwazaki2020}.

Fiber pigtailed PPLN waveguides have consequently enabled compact, alignment free squeezed light sources\cite{kashiwazaki2021, takanashi2020,kashiwazakiOver8dBSqueezedLight2023}. Fully guided wave squeezing has been demonstrated at telecommunication wavelengths \cite{kaiser2016, domeneguetti2023}, while thin film lithium niobate devices provide a rapidly developing route towards further photonic integration \cite{shi2025,williamsUltrafastAllOpticalMeasurement2025,parkSinglemodeSqueezedlightGeneration2024}. An all fiber implementation is particularly attractive for sensing and communication: it suppresses beam pointing drift, requires no free space realignment, and interfaces directly with existing telecommunication infrastructure. Eliminating the resonator does not, however, eliminate the need to control the detected quadrature. In balanced homodyne detection, the measured quadrature is determined by the phase between the squeezed field and the local oscillator (LO). 
\begin{figure*}[ht!]
    \centering
    \includegraphics[width=0.8\textwidth]{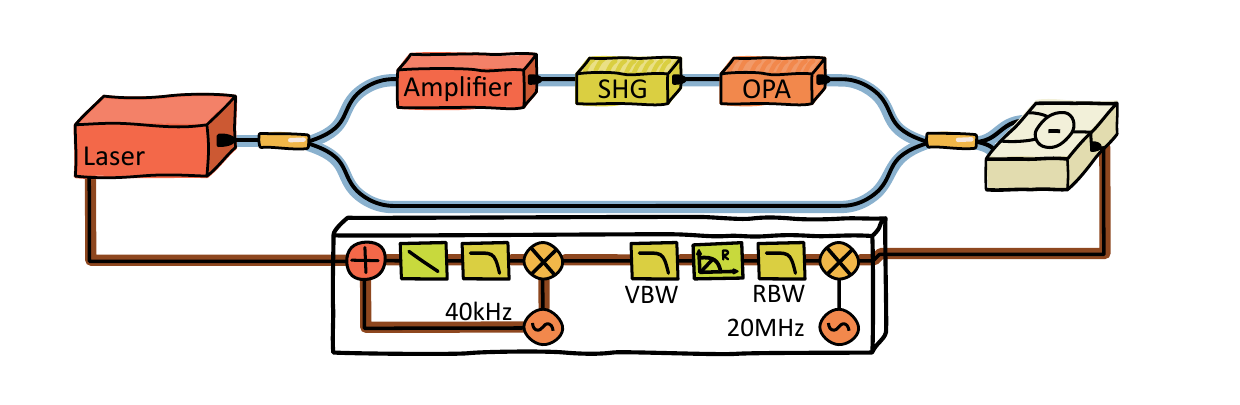}
    \caption{Schematic of the detection and control system for the experiment. The seed laser is split between a local oscillator and squeezing path. The squeezing path consists of fiberized amplification, waveguide second harmonic generation, attenuation control and waveguide downconversion processes (OPA). The squeezer arm in is approximately 10m longer than the LO arm. All signal recovery and control is done on a Moku: Pro platform. A zero-span measurement is constructed using the lock-in amplifier module; mixing down at 20 MHz, 300 kHz RBW, magnitude calculation, 100 kHz VBW. The control signal is generated using a second lock-in amplifier; mixing down at 40 kHz, 3 kHz LPF, 100 Hz integrator controller, 40 kHz tone addition. Not shown is the out-of-loop detection using a Rohde and Schwarz spectrum analyzer, which measures directly from the balanced photodetector output.}
    \label{fig:setup}
\end{figure*}
Phase noise (intrinsic and control system induced) couples a fraction of the anti-squeezed variance into measured squeezing\cite{takeno2007, svanberg_noise_2026}. This effect becomes increasingly important at high parametric gain because it grows rapidly, whereas the observable squeezing is ultimately bounded by optical loss. Consequently, increasing the pump power can cause the measured squeezing to saturate and eventually degrade, even while the squeezing generated inside the waveguide continues to increase. In order to mitigate phase noise, two principal approaches are used to stabilize the homodyne quadrature. Coherent control schemes introduce frequency shifted auxiliary fields from which phase-sensitive error signals are derived \cite{vahlbruch2006, kwan2024}. Such schemes can provide high signal-to-noise ratio, allowing for stable operation at audioband frequencies, but require additional optical fields, frequency shifting hardware, and careful isolation of technical noise carried by the control fields.  Quantum noise locking (QNL), by contrast, constructs the error signal from the quadrature dependence of the measured noise variance itself \cite{mckenzie2005}. A small phase dither is applied to the homodyne angle, and the resulting modulation of the detected noise power is demodulated. The error signal crosses zero at both the squeezed and anti-squeezed quadratures, allowing either extrema to be selected by the feedback polarity. QNL therefore requires no coherent pilot field in the squeezed mode, although its stability depends on the variance contrast and on the bandwidth and averaging time used to estimate the noise power. The method has also been applied to phase stabilized measurements of squeezed vacuum distributed over an optical fiber link \cite{verclas2026}. 

An important practical consideration in the QNL scheme is the choice of phase actuator. In free space homodyne detectors, the relative phase is commonly controlled using a piezo actuated mirror. Fiber implementations generally replace this with a piezoelectric fiber stretcher or an in-line electro-optic phase modulator. These devices exhibit mechanical resonances and have a limited actuation range. For these reasons, we instead propose to use the laser frequency to control the homodyne phase. Because the squeezed field and the local oscillator experience an effective differential optical delay, denoted by $\tau_{\mathrm{eff}}$, a small change in the laser frequency, $\delta\nu$, produces a change in the measured quadrature angle of $2\pi\tau_{\mathrm{eff}}\delta\nu$. The QNL error signal can therefore be fed directly to the laser frequency actuator, allowing the measured quadrature to be controlled without adding a phase control component to either fiber path. The achievable feedback bandwidth is then determined by the laser-actuator response and the frequency-to-phase conversion coefficient $2\pi\tau_{\mathrm{eff}}$.

This method can be implemented in different squeezed light applications. In stimulated and coherent anti-Stokes Raman microscopy~\cite{casacio2021,bergma_squeezed_2026}, where photodamage limits the probe power, the use of squeezed vacuum increases the imaging speed at a fixed dose; provided the frequency excursion of the locked laser is small compared with typical Raman linewidths of $>$100\,GHz. The QNL scheme proposed here has the potential to ensure compatibility with such Raman setups. In fiber gyroscopes and other fiber interferometric sensors~\cite{ mehmet_demonstration_2010}, where Brillouin scattering and the Kerr effect limit the power, laser frequency modulation is already used for phase-generated-carrier readout~\cite{dandridge_homodyne_1982} and can then serve as the phase actuator as well. Our source can also be used for absolute calibration of photodetector quantum efficiency~\cite{vahlbruch_detection_2016}, for which the approach requires a freely tunable laser and stabilizes one homodyne phase per laser. This method also extends to on-chip integrated squeezed light sources, where fiber stretchers cannot be used.

In this Letter, we demonstrate this approach using a continuous wave, single pass, type-0 PPLN waveguide squeezer at 1545~nm, with fiber coupled generation, delivery, and homodyne detection. We characterize the QNL error signal (see Supp. 1.1), investigate the time domain behavior as the feedback loop is engaged, and demonstrate controlled operation at both the squeezed and anti-squeezed quadratures. We subsequently measure the locked quadrature variances as a function of pump power and use their joint evolution to infer the total optical efficiency and residual phase noise. The distinguishing feature of the present architecture is therefore the combination of a single-pass waveguide squeezer, quantum-noise-derived feedback, and direct laser-frequency actuation, providing quadrature stabilization without an auxiliary coherent control field or an additional in-line optical phase actuator.

\section{Experimental Setup}
A Koheras E15 Adjustik laser by NKT Photonics is used as seed laser and its output of 40 mW is split between a local oscillator field and a second harmonic seed field, the latter which is amplified using a NKT Photonics Boostik amplifier to 907 mW. The amplified light is used to pump a fiber-coupled non-linear waveguide (NTT Innovative Devices) and produces second harmonic power at 772 nm. The squeezing pump is injected into a second non-linear waveguide for down-conversion.

The squeezing field and the local oscillator field are recombined using a New Focus 50/50 fiber beam splitter with the outputs measured using a Wieserlabs WL-BPD1GA balanced photodiode with approximately 80\% quantum efficiency, 30 dB common mode rejection ratio (CMRR) and 1 GHz detection bandwidth.

For quantum noise locking, a dither signal is applied by modulating the laser's optical frequency. As the introduction of a dither signal degrades the recoverable squeezing, we use the minimal modulation depth that would still maintain locked operation. For a modulation dither frequency of 40 kHz, we found a minimum modulation depth of 10 mVpp, corresponding to a peak-peak laser frequency modulation depth of $80.9 \pm 3.7$~kHz, measured by beating our seed laser with a Koheras X15 Adjustik laser and measuring the peak-peak frequency distance.

Following photo detection, the output voltage is digitized by a Moku:Pro instrumentation platform used for the demodulation and control implementation. In the Moku:Pro, we perform a zero-span measurement at 20 MHz using the lock-in amplifier module to select the detection frequency, with a 300 kHz low pass filter, acting as a resolution bandwidth filter, followed by magnitude calculation. The zero-span output is additionally filtered by a 100 kHz low pass filter acting as a video bandwidth filter. 

The demodulation for the dither locking is achieved using a second lock-in amplifier (Laser Lockbox Instrument), mixing down at the dither frequency of 40 kHz, which is inside the pass band for the video filter in the previous stage. Following mixing, the dither frequency and its harmonic is removed with another low pass filter with a 3 kHz corner. The recovered error signal is then passed to an integrator controller with a unity gain frequency of 100 Hz. The dither signal is added to the output of the controller and used to modulate the fast piezo input on the laser controller. The polarity of the lock could be inverted to switch the lock between squeezing and anti-squeezing lock points. The lock is characterized in Supp. 1.1 and the loop bandwidth is measured to be 40 Hz.
\section{Squeezing Measurement}
\begin{figure}[h!]
    \centering
    \includegraphics[width=1\linewidth]{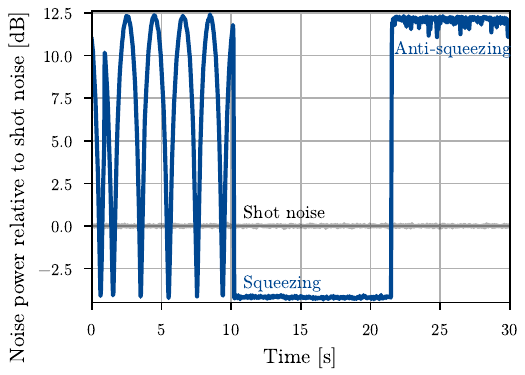}
    \caption{Noise power at 20\,MHz relative to shot noise (gray), recorded in zero span (RBW 300\,kHz, VBW 3\,kHz) at a pump power of 380\,mW and a dither depth of 10\,mV. The laser frequency is ramped for the first 10\,s, sweeping the homodyne angle. The lock is then engaged on the squeezed quadrature ($-4.1$\,dB) and, at 21\,s, the feedback polarity is inverted to lock on the anti-squeezed quadrature ($+12.1$\,dB).}
    \label{fig:lockTD}
\end{figure}
\begin{figure}[h!]
    \centering
    \includegraphics[width=0.95\linewidth]{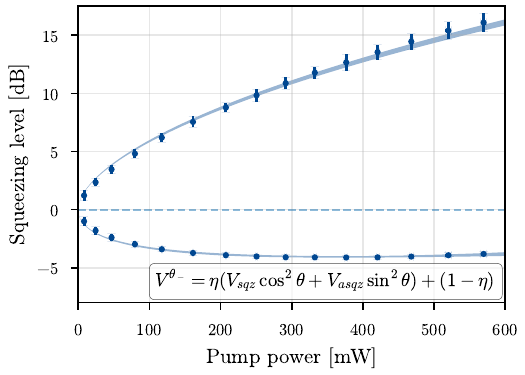}
     \caption{Squeezing and anti-squeezing at 20\,MHz versus pump power at a dither depth of 10\,mV. Each point is the mean and standard deviation of a 10\,s zero-span trace and the pump power assessed from the measured 772~nm output of the OPA. The squeezing saturates at high pump power because phase noise couples anti-squeezing into the measurement of squeezing; an indication of a loss dominant readout.}
    \label{fig:SqueezingVsPower}
\end{figure}

We first record a zero-span measurement in the time domain using a Rohde and Schwarz FSV3-B710 spectrum analyzer, to demonstrate the system operation, here plotted in Fig. \ref{fig:lockTD}. We start the measurement as the system is scanned over the squeezing angle before being locked to squeezing and anti-squeezing quadratures respectively. We show in this plot that we are able to lock to a squeezing level of 4.1 dB and an anti-squeezing level of 12.1 dB relative to shot noise.
We proceed to characterize the squeezing performance of the system by reducing the second harmonic pump power and measuring the squeezing and anti-squeezing levels. For each measurement, the system is locked to the respective quadrature and recorded using the spectrum analyzer. Each measurement uses the same spectrum analyzer configuration with a zero-span frequency of 20 MHz, a resolution bandwidth of 300 kHz, and a video bandwidth of 3 kHz. The resulting squeezing traces are shown in Fig. \ref{fig:SqueezingVsPower}. We fit the measured squeezing and anti-squeezing levels to infer the waveguide efficiency $\alpha$, the total optical efficiency $\eta$, and residual phase noise of the system, which can be equivalently modeled as a phase offset $\theta$ \cite{aoki_squeezing_2006, sqz_experiments_chapter}.

An orthogonal distance regression fit gives us a total optical efficiency of $0.66 \pm 0.01$, an OPA efficiency of $7.08 \pm 0.12$~1/W, and a phase noise of $38.88 \pm 4.33$~mrad for our system. The fitted total optical efficiency corresponds well to our measured and estimated $\eta_{\text{tot}}$ of 0.49-0.71, which has a great uncertainty due to the fact that we are unable to distinguish the measured in-coupling loss of the OPA from the measured in- and out-coupling and transmission loss of the OPA. Our biggest loss sources are the OPA transmission and out-coupling efficiency and the quantum efficiency of the photodetector (see Supp. 1.2).
\begin{figure}[h!]
    \centering
    \includegraphics[width=0.9\linewidth]{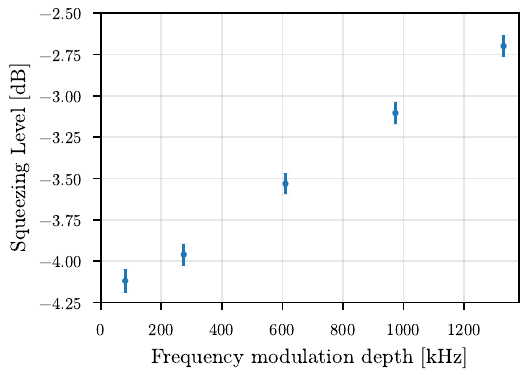}
    \caption{Squeezing measurement as a function of frequency modulation depth. The highest level of squeezing, when varying the pump power, is plotted here.
    }
    \label{fig:SqueezingVsTheta}
\end{figure}
To determine the impact of the dither on the phase noise, we repeated the pump-power scan at larger dither depths. Figure~\ref{fig:SqueezingVsTheta} shows the highest squeezing level of each scan. The dither acts as additional phase noise that couples anti-squeezing into the measured quadrature, so the squeezing falls as the depth increases.

\begin{figure}[h!]
    \centering    \includegraphics[width=\linewidth]{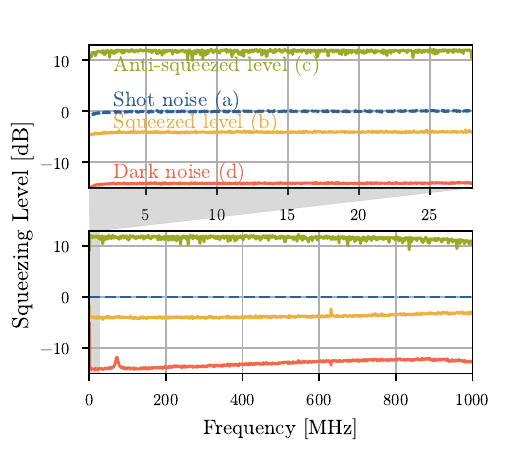}
    \caption{Balanced homodyne spectrum measured over a 1~GHz bandwidth and a 30~MHz bandwidth from DC. We see the squeezing level of 4 dB is maintained above approximately 1 MHz. Below 1 MHz the laser has a broad relaxation oscillation RIN peak and the detector has a 300~kHz AC corner.}
    \label{fig:sigspectra}
\end{figure}

The final measurement we include is a measurement of the squeezing trace as a function of detection frequency. The spectra is shown in Fig. \ref{fig:sigspectra}, where (a) is the shot noise level, (b) is the squeezing locked system, (c) the anti-squeezing locked system and (d) the photodetector dark noise floor. Here we see that we have broadband squeezing from electronic sideband frequencies of 1 MHz to over 1~GHz. We see that with the lock enabled, the system is able to operate broadband squeezing across its entire operational frequency range. The low frequency roll down in noise arises from the relative intensity noise of the seed laser, which has a broad relaxation oscillation RIN peak below 1 MHz, and the photodetector having a 300~kHz AC corner.
\section{Conclusion}
We have demonstrated quantum noise locking of an all-fiber, single pass squeezed light source using the laser frequency as the only phase actuator, and measured 4.1\,dB of squeezing and 12.1\,dB of anti-squeezing at 20\,MHz, with squeezing observed from 1\,MHz to 1\,GHz. The scheme applies to any shot noise limited measurement at MHz to GHz sideband frequencies in which one laser supplies both the pump and the local oscillator. The method could especially apply to on-chip integrated squeezed light sources, as one less active component would be needed to be fabricated.

\begin{backmatter}
\bmsection{Funding} 
HK, ES, DV and VBA would like to acknowledge the support from the Swedish Research Council (VR starting grant 2023-0519), G{\"o}ran Gustafsson Prize for early career researchers and the Wallenberg Center for Quantum Technology (WACQT) in Sweden. 

\bmsection{Acknowledgments}
CPB would like to acknowledge his role as Associate Investigator with the OzGrav and COMBS Australian Research Council Centres of Excellence.

\bmsection{Disclosures} The authors declare no conflicts of interest.

\bmsection{Data availability} Data underlying the results presented in this paper are not publicly available at this time but may be obtained from the authors upon reasonable request.

\bmsection{Supplementary} See Supplement 1 for supporting content.
\end{backmatter}


\bibliography{Bibliography}
\appendix

\section{Lock characterization}\label{Supp:lock_characterization}
\begin{figure}[h]
    \centering
    \includegraphics[width=0.95\linewidth]{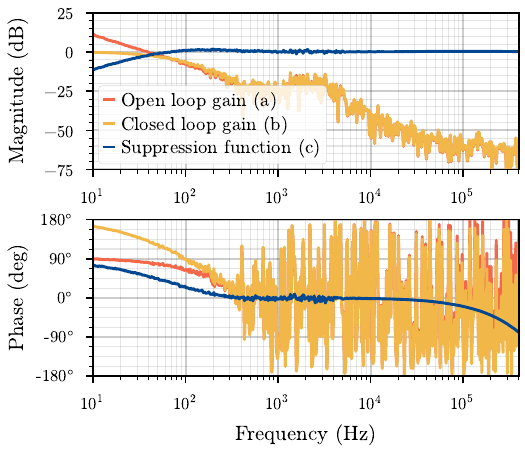}
    \caption{Measured control loop response. (a) open loop response, (b) closed loop response and (c) the suppression function. The measured response confirms a loop bandwidth of 40 Hz for the system.}
    \label{fig:loopresponse}
\end{figure}
For the loop response measurement, we use an additional Moku:Lab running the Bode analyzer instrument to measure the controller suppression function, closed loop gain and open loop gain and are plotted in Fig. \ref{fig:loopresponse}. From this we confirm a loop bandwidth of 40 Hz. The current parameter settings were chosen for this proof of principle experiment but can be changed in order to increase the loop bandwidth. 
\section{Squeezing loss budget}\label{Supp:loss_budget}
To characterize the losses in the OPA we use the 1550 nm seed port to measure the interface and coupling losses. Similarly, we measure losses through the combining fiber coupler and the electronic noise is taken as the shot noise-dark noise clearance. All values are shown in Tab. \ref{tab:budget}, resulting in a total efficiency, $\eta_{\text{tot}}$ of 0.49. Important to note here, though, is that the measurement of the OPA loss contains in-coupling loss as well as coupling loss of a mating sleeve, which does not contribute to the loss of squeezing. Assuming that these loss sources contribute to between 0 and 1.3~dB of measured loss, we estimate that the overall transmission efficiency is between 0.63-0.92.
The fitted optical efficiency of 0.66 will then  correspond well to our measured and estimated $\eta_{\text{tot}}$, which is around 0.49-0.71. Hence, our biggest loss sources are the OPA out-coupling efficiency and the quantum efficiency of the photodetector.
\begin{table}[htbp]
\centering
\caption{Squeezer efficiency budget including measured breakdown for the OPA and fiber coupler. The photodiode efficiency is given by component specifications. Electronic noise is defined by the shot noise- dark noise clearance \cite{appel_electronic_2007}. Measurements were made at 1550 nm.}
\begin{tabular}{l r}
\hline
\multicolumn{1}{l}{Term} & \multicolumn{1}{c}{$\eta_i$} \\
\hline
\shortstack[l]{\\OPA in-coupling, transmission\\and out-coupling efficiency} & 0.68  \\
Coupler excess losses   & 0.93 \\ 
Photodetector quantum efficiency   & 0.80  \\
Electronic noise     & 0.96 \\
\hline
\end{tabular}
\label{tab:budget}
\end{table}

\end{document}